\documentclass{article}
\title{Rational factorizations}
\author{Clelia De Felice, Eugene Gilburg, Dominique Perrin,\\ Christophe Reutenauer}
\usepackage{amsmath,amscd}
\usepackage{amssymb}
\usepackage{theorem}

\usepackage{tikz}
\usepackage{url}
\newtheorem{theorem}{Theorem}[section]

\newtheorem{lemma}[theorem]{Lemma}

{\theorembodyfont{\rmfamily}%
  \newtheorem{example}[theorem]{Example}
   }
\newenvironment{proof}{\noindent\textit{Proof.}}
{\QED\vskip\theorempostskipamount}
\newenvironment{proofof}[1]{\noindent\textit{Proof \protect{#1}.}}
{\QED\vskip\theorempostskipamount}
\def\petitcarre{\vrule height4pt width 4pt depth0pt}
\def\QED{\relax\ifmmode\eqno{\hbox{\petitcarre}}\else{%
  \unskip\nobreak\hfil\penalty50\hskip2em\hbox{}\nobreak\hfil
  \petitcarre
  \parfillskip=0pt \finalhyphendemerits=0\par\smallskip}
  \fi}

  \DeclareMathOperator{\Card}{Card}
  \DeclareMathOperator{\Supp}{Supp}
  \def\u(#1){\underline{#1\!}\,}

  \newcommand{\Z}{\mathbb{Z}}

  \newcommand{\cS}{\mathcal S}
  \newcommand{\cT}{\mathcal T}

  \newcommand\norm[1]{\lVert#1\rVert}

\begin{document}
\maketitle
\begin{abstract}
We prove several results concerning factorizations related to maximal codes. The main result is a characterization of a maximal rational code $X$ by a factorization $1-\u(X)=P(1-\u(A))Q$, where
$P,Q$ are bounded rational series with thin support. We prove two other results giving counter-examples to variants of this statement.
\end{abstract}
\section{Introduction}
The theory of variable-length codes is the object of several conjectures. Many of them hold back to Sch\"utzenberger, who
is considered as the father of this theory. He proved a result known as the commutative factorization theorem:  For every finite maximal code, the commutative polynomial
$\underline{\underline{X}}$ associated to $X$ factorizes as
\begin{equation}
1-\underline{\underline{X}}=P(1-\underline{\underline{A}})Q
\end{equation}
where $P,Q$ are two polynomials in $\Z[A]$ such that $P,Q\ne 1$ unless $X$ is a prefix code or a suffix code \cite{schutzenberger1965b}.
He conjectured that the polynomial $PQ$ has positive coefficients, which is equivalent to $X$ being commutatively prefix, that is, some rearrangement of the letters in the words of $X$ makes $X$ a prefix code (see~\cite{BerstelPerrinReutenauer2009}).


The major progress since the commutative factorization theorem  is the noncommutative polynomial factorization theorem of \cite{Reutenauer1985}, asserting that
a finite set $X$ is a maximal code if and only if the noncommutative characteristic polynomial $\u(X)$ of $X$ satisfies
\begin{equation}\label{eqPolynomialFact}
1-\u(X)=P(1-\u(A))Q
\end{equation}
or equivalently
\begin{equation}\label{eqPolynomialFactInv}
\u(A)^*=Q\u(X)^*P,
\end{equation}
for some noncommutative polynomials $P,Q$ with coefficients in $\Z$.

This paper proves three results complementing the polynomial factorization theorem.

The first one (Theorem~\ref{theoremBoundedRationalFact}) asserts that  a rational set $X$ is a maximal code if and only if a factorization \eqref{eqPolynomialFact} exists with $P,Q$ replaced by bounded rational series $P,Q$ with thin support.

The proof uses the well-known fact that a rational code is thin, that is, there exists a word which is not a factor of a word in $X$.

The second one (Theorem \ref{theoremNonRational}) shows that that there is no formulation of Theorem \ref{theoremBoundedRationalFact} in which the
family of bounded rational series   could be replaced by the family of bounded series with thin support: it asserts that there exists a thin maximal code $X$ such that there are no bounded series $P,Q$ with thin support such that \eqref{eqPolynomialFact} holds.

The last one (Theorem \ref{theoremNonFreeFact}) shows that there exists a rational submonoid $M$ and rational series $P,Q$
such that
\begin{equation}\label{eqNonFreeInv}
\u(A)^*=Q\u(M)P,
\end{equation}
although $M$ is not free. This contrasts with the case where $\u(M)=\u(X)^*$ and $P,Q$ are bounded since \eqref{eqNonFreeInv}
gives \eqref{eqPolynomialFactInv}, which implies by Theorem~\ref{theoremBoundedRationalFact} that $X$ is a code and therefore that $M=X^*$ is free. This example gives also a counter-example to an open problem concerning monoidal factorizations of free monoids \cite{Krob1987} (see also \cite[p. 592]{BerstelPerrinReutenauer2009}).

\section{Preliminaries}
We give a brief introduction to rational languages, codes, and series. See  \cite{BerstelPerrinReutenauer2009} or
 \cite{BerstelReutenauer2010} for a more detailed introduction.
\subsection{Rational languages}
We denote by $A^*$ the free monoid on the set $A$. The empty word is denoted by $\varepsilon$.
We denote $A^+=A^*\setminus\{\varepsilon\}$.

For a set $X\subset A^*$, we denote by $X^*$ the submonoid generated by $X$.

A \emph{Bernoulli distribution} on $A$ is a morphism $\pi\colon A^*\to [0,1]$ such that $\sum_{a\in A}\pi(a)=1$.
It is \emph{positive} if $\pi(a)>0$ for every $a\in A$.
For a set $X\subset A^*$, we denote $\pi(X)=\sum_{x\in X}\pi(x)$ (which may be infinite).
A Bernoulli distribution defines a discrete probability measure on each set $A^n$ for $n\ge 1$.

A set $X\subset A^*$ is \emph{rational} if it can be obtained from finite subsets using a finite number of
sums, products and star operations.

A set $X\subset A^*$ is \emph{recognizable} if there is a monoid morphism $\varphi\colon A^*\to M$ from
 $A^*$ onto a finite monoid $M$ such that $X=\varphi^{-1}(P)$ for some $P\subset M$ (we say in this case that $\varphi$ \emph{recognizes} $X$).

 The \emph{syntactic monoid} of $X\subset A^*$ is the quotient of $A^*$ by the equivalence $u\equiv v$ if for every $r,s\in A^*$, one has
 $rus\in X\Leftrightarrow rvs\in X$. The morphism from $A^*$ onto the quotient is called the \emph{syntactic morphism} of $X$. The syntactic morphism of $X$ recognizes $X$ and
 factorizes through every morphism recognizing $X$.

  The family of recognizable sets
 is closed under Boolean operations. It is also closed under residuals, where for $X,Y\subset A^*$, the residuals
 $X^{-1}Y$ and $XY^{-1}$ are defined by
 \[
 X^{-1}Y=\{u\in A^*\mid Xu\cap Y\ne\emptyset\},\quad XY^{-1}=\{u\in A^*\mid uY\cap X\ne\emptyset\}.
 \]
 By Kleene's theorem, on a finite alphabet, rational sets coincide with recognizable sets \cite[Theorem 1.4.13]{BerstelPerrinReutenauer2009}.

A set $X\subset A^*$ is \emph{thin} if there is a word $w\in A^*$ such that $X\cap A^*wA^*=\emptyset$.
Otherwise $X$ is \emph{dense}.

If $X$ is a thin set, then $\pi(X)<\infty$ for every positive Bernoulli distribution $\pi$
(see~\cite[Proposition 2.5.12]{BerstelPerrinReutenauer2009}).

\subsection{Codes}

A set $X\subset A^+$ is a \emph{code}
if $X^*$ is free with basis $X$.

A set $X\subset A^+$ is  a \emph{prefix code} (resp. a \emph{suffix code}) if no word of $X$ is a proper prefix (resp. suffix) of some word of $X$. Equivalently, $X$ is prefix if two distinct words in $X$ are incomparable for the prefix order (resp. suffix order).
The prefix (resp. suffix) order is defined by $u\le v$ is $u$ is a prefix (resp. suffix) of $v$.

For every code $X$ and every Bernoulli distribution $\pi$, one has $\pi(X)\le 1$ (see \cite[Theorem 2.4.5]{BerstelPerrinReutenauer2009}).

A code $X\subset A^+$ is \emph{maximal} in $A^*$ if it is not strictly included in another code $X'\subset A^+$.

Every rational code is thin \cite[Proposition 2.5.20]{BerstelPerrinReutenauer2009}.

The following is  \cite[Theorem 2.5.16]{BerstelPerrinReutenauer2009}.
\begin{theorem}\label{theoremMaximalDense}
For a thin code $X$, the following conditions are equivalent :
\begin{enumerate}
\item[(i)] $X$ is maximal.
\item[(ii)] $X^*$ is dense.
\item[(iii)] There exists a positive Bernoulli distribution $\pi$ such that $\pi(X)=1$.
\item[(iv)] For every positive Bernoulli distribution $\pi$, one has $\pi(X)=1$.
\end{enumerate}
\end{theorem}
\subsection{Series}
A $\Z$-series is a map $S\colon A^*\to\Z$. The value $(S,w)$ of $S$ on a word $w\in A^*$ is called the \emph{coefficient} of $w$.
A $\Z$-series with a finite number of nonzero coefficients is called a $\Z$-polynomial.
Given two $\Z$-series $S,T$, their sum is the $\Z$-series defined by $(S+T,w)=(S,w)+(T,w)$.
Their product $ST$ is the $\Z$-series defined by
\[
(ST,w)=\sum_{w=uv}(S,u)(T,v).
\]
The \emph{star} of a $\Z$-series $S$ such that $(S,\varepsilon)=0$ is the $\Z$-series $S^*$ defined by
\[
S^*=1+S+S^2+\cdots
\]
Thus $S^*$ is the inverse of $1-S$.

A $\Z$-series is \emph{rational} if it can be obtained from $\Z$-polynomials using a finite number of sums, products and star operations.

The \emph{support} of a $\Z$-series $S$, denoted $\Supp(S)$, is the set of words $w$ such that $(S,w)\ne 0$.
For a set $X\subset A^*$, we denote by $\u(X)$ its characteristic series. Then the set $X$ is rational if and only if the series $\u(X)$
is rational. Note that  $X$ is a code if and only if
\[
\u(X)^*=\u(X^*).
\]

The following result is proved in \cite{Reutenauer1985}.
\begin{theorem}\label{theoremFiniteFactorization}
A finite set $X\subset A^+$ is a maximal code if and only if there exist two $\Z$-polynomials $P,Q$ such that
$1-\u(X)=P(1-\u(A))Q$.
\end{theorem}
It is conjectured that $P,Q$ can be chosen to be characteristic polynomials (factorization conjecture, see \cite[Chapter 14, p. 495]{BerstelPerrinReutenauer2009}).

The existence of such a  factorization is clear when $X$ is a maximal prefix code, since then
\[
1-\u(X)=\u(P)(1-\u(A)),
\]
where $P$ is the set of proper prefixes of the words of $X$ \cite[Proposition 3.3.6]{BerstelPerrinReutenauer2009}.

The following is from \cite[Example 14.1.3]{BerstelPerrinReutenauer2009}.
\begin{example}
The finite set
\[
X=\{a^4,ab,aba^6,aba^3b,aba^3ba^2,aba^2ba,aba^2ba^3,aba^2b^2,aba^2b^2a^2,b,ba^2\}
\]
is a maximal code on the alphabet $A=\{a,b\}$. One has the factorization $1-\u(X)=P(1-\u(A))Q$ with
\[
P=1+a+aba^2+aba^3+aba^2b,\quad Q=1+a^2.
\]
\end{example}

\section{Bounded rational factorizations}

The following result answers a question from \cite{Reutenauer1985}. It was obtained using AI (see~\cite{GilburgBoundedRational2026}).
\begin{theorem}\label{theoremBoundedRationalFact}
A set $X\subset A^+$ is a rational maximal code on the alphabet $A$ if and only if there exist bounded rational $\Z$-series
$P,Q$ with thin support such that
\begin{equation}\label{eqFact}
1-\u(X)=P(1-\u(A))Q.
\end{equation}
\end{theorem}
Theorem \ref{theoremBoundedRationalFact} was conjectured in \cite{Reutenauer1985} and it was indicated that the proof of the ``if part'' could be adapted from the
proof \cite[Theorem 2]{Reutenauer1985}.

The proof uses the following notions. Let $X$ be a thin maximal code.
A word $w$ is \emph{left completable} in $X^*$ if it is a suffix of a word in $X^*$.
A word $w$ is \emph{strongly left completable} in $X^*$ if for every $u\in A^*$, the word $uw$ is left completable in $X^*$.
A word $w$ is \emph{right simplifying} for $X$ if for every $x\in X^+$ and $u\in A^*$ such that $uwx\in X^*$, one has $uw\in X^*$.

A two-sided \emph{ideal} of a monoid $M$ is a nonempty subset $K$ such that $MKM\subset K$.
When $M$ is finite, the intersection of all two-sided ideals of $M$ is an ideal, called the
 \emph{minimal ideal} of $M$.


 The following is \cite[Proposition 12.2.7]{BerstelPerrinReutenauer2009}.
\begin{lemma}\label{lemmaSimplifying}
Let $X\subset A^+$ be a thin maximal code.
Let $\varphi\colon A^*\to M$ be the syntactic morphism of $X^*$.
Let $K$ be the minimal ideal of $M$. Then every  word $w\in\varphi^{-1}(K)$ left completable in $X^*$, is strongly left completable in $X^*$
and right simplifying for $X$.
\end{lemma}
In particular, if $X$ is a thin maximal code, the sets of words strongly left completable in $X^*$ and right simplifying for $X$ are both nonempty.
Indeed, since $X$ is a thin maximal code, the set $X^*$ is dense by Theorem~\ref{theoremMaximalDense}, and therefore
$\varphi^{-1}(K)\cap X^*\ne\emptyset$.

\begin{proofof}{of Theorem~\ref{theoremBoundedRationalFact}}
Assume first that $X$ is a rational maximal code on the alphabet $A$. Let $S$ be the set of suffixes of the words of $X^*$
and let $Y$ be the suffix code such that $Y=AS\setminus S$. Then
\[
1-\u(Y)=(1-\u(A))\u(S).
\]
Set
\[
P=\u(Y)^*,\quad Q=\u(S)(1-\u(X)).
\]
We then have  the factorization
\[
1-\u(X)=\u(Y)^*(1-\u(Y))(1-\u(X))=P(1-\u(A))\u(S)(1-\u(X))=P(1-\u(A))Q.
\]

The set $S$ is  rational  (it is recognizable as a residual of $X^*$). Thus $P$ and $Q$ are rational series.
Let us prove that they are bounded with thin support. First, $P$ is a characteristic series and is thus bounded.


We claim that $Y$ is not a maximal  code. Indeed, let $w\in A^*$ be strongly left completable in $X^*$ (it exists by Lemma~\ref{lemmaSimplifying}).
Then for every $u\in A^*$, the word $uw$ is left completable in $X^*$. It follows that we cannot have $uw=vy$ for some word
$v$ and some $y\in Y$: otherwise, $y$ is a suffix of $uw\in S$, hence $y\in S$, a contradiction.  Therefore $A^*w\cap A^*Y=\emptyset$. This shows that $Y\cup\{w\}$ is a suffix code and thus that $Y$ is not a maximal suffix code. Since $Y$ is a rational code, it is thin, and therefore
$Y$ is not a maximal code (by \cite[Theorem 3.3.8]{BerstelPerrinReutenauer2009}).

Since $Y$ is thin and not a maximal code, the set $Y^*$ is thin by Theorem~\ref{theoremMaximalDense}. Therefore the support of $P$ is thin.

Let us show that the support of $Q$ is also thin. Since $Q=\u(S)-\u(S)\u(X)$, the coefficient $(Q,w)$ of a word $w$ is $(Q,w)=1-n(w)$ where $n(w)$ is the number of factorizations of $w$ as $w=sx$ with $s\in S$ and $x\in X$. Consider first the set $Q_+$ of words $w$ such that $(Q,w)>0$.  If $w\in Q_+$, then
 $w$ is in $S$ and $n(w)=0$. Since $w$ is in $S$, we have
 $w=sx_1\cdots x_n$
with $s$ a suffix of $X$, $x_i\in X$ and $n\ge 0$. Since $n(w)=0$, we have $n=0$.  Thus $Q_+$ is contained in the set of suffixes of $X$, and is therefore thin.
To show that the set $Q^-$ of words $w$ such that $(Q,w)<0$ is thin, we proceed as follows.
We first remark that, since $Q=\u(S)-\u(S)\u(X)$ and $SX\subset S$, a word $v$ is in $Q^-$ if and only if $n(v)>1$.
Consider a word $w\in\varphi^{-1}(K)$ where $\varphi\colon A^*\to M$ is the syntactic morphism of $X^*$ and $K$ is the minimal ideal of $M$.
Let $u\in A^*$ be a word which is not a factor of a word in $X$ (it exists since $X$ is thin). We claim that $wu$ is not a factor of a word in $Q^-$. Indeed, suppose that $pwur\in Q^-$. Let $pwur=sx=s'x'$ with $s,s'\in S$ and $x,x'\in X$ with $x\ne x'$.  By the choice of $u$, the word
 $w$ is a factor of $s$ and therefore $s$ is in $\varphi^{-1}(K)$.
Let $t'$ be such that $t's'\in X^*$. Since $s$ is right simplifying (by Lemma \ref{lemmaSimplifying}) and since $t'sx=t's'x'$ is in $X^*$, we have $t's\in X^*$. Since $X$ is a code, $(t's)x =(t's')x'$ implies $x=x'$, a contradiction. This proves the claim. Thus, $Q^-$ is thin,
which implies that  $\Supp(Q)=Q_+\cup Q_-$ is thin.

Finally, $Q$ is bounded. Let indeed $\varphi\colon A^*\to M$ be a morphism recognizing $X^*$. We claim that for every $w\in A^*$,
 the number of pairs $(s,x)\in S\times X$ such that $w=sx$ is bounded by $\Card(M)$. Indeed, suppose that  $s,s'\in S$
 and $x,x'\in X$ satisfy $sx=s'x'$. If $\varphi(s)=\varphi(s')$, we can find a word $u$ such that $us,us'\in X^*$
 (indeed, if $us\in X^*$, then $us'$ is also in $X^*$ because $\varphi$ recognizes $X^*$). Then $x=x'$
 since $X$ is a code. This proves the claim. It shows that for every $w$, the coefficient $(Q,w)=(\u(S),w)-(\u(S)\u(X),w)$ is such that $1-\Card(M)\le (Q,w)\le 1$. Therefore $Q$ is bounded.

 Let us now prove the other implication. Let $X\subset A^+$ be such that $1-\u(X)=P(1-\u(A))Q$ for some bounded rational series
$P,Q$ with thin support. Since $\u(X)=P(\u(A)-1)Q+1$, the series $\u(X)$ is rational, which implies that the set $X$ is rational (by \cite[Theorem 3.2.10]{BerstelReutenauer2010}). It is also thin because
$X\subset \Supp(P)A\Supp(Q)$ and that the product of thin sets is thin. Let us show that $X^*$ is dense. For this, let $u$ (resp. $v$) be  a word which is not a factor of a word in the support of $P$ (resp. $Q$). Since $\u(A)^*=Q\u(X)^*P$, the word $vwu$ has a factorization $qxp$ where $q$ (resp. $p$) is in the support of $Q$ (resp. $P$) and $x\in X^*$. By the choice of $u,v$, the word $w$ must be a factor of $x$. This shows that
$X^*$ is dense. Next, let $\pi$ be a positive Bernoulli distribution on $A^*$. For a series $T$, set
\begin{equation}\label{eqfS}
f_T(z)=\sum_{n\ge 0}\Bigl(\sum_{w\in A^n}(T,w)\pi(w)\Bigr)z^n
\end{equation}
Then, since $T\mapsto f_T(z)$ is a ring morphism and since $f_{\u(A)}(z)=z$, it follows from \eqref{eqFact} that
\begin{equation}\label{eqfX}
1-f_{\u(X)}(z)=f_P(z)(1-z)f_Q(z).
\end{equation}
Let $m=\max\{|(P,w)|\mid w\in A^*\}$. Then $|f_P(1)|\le m\pi(\Supp(P))$.
 Since $\Supp(P)$ is thin, we have $\pi(\Supp(P))<\infty$ and therefore  $|f_P(1)|<\infty$. Similarly $|f_Q(1)|<\infty$.
 Since $\pi(X)=f_{\u(X)}(1)$, it then follows from \eqref{eqfX} that $\pi(X)=1$. By \cite[Theorem 2.5.19]{BerstelPerrinReutenauer2009}
 a thin set $X$ such that $X^*$ is dense and $\pi(X)=1$ is a code. Therefore $X$ is a maximal code.
\end{proofof}

\section{Unbounded thin factorizations}
An additional result, answering another question from \cite{Reutenauer1985}, shows that there is no analogue of Theorem~\ref{theoremBoundedRationalFact} in which bounded  rational series are replaced by bounded series with thin support. It was also obtained using AI (see~\cite{GilburgBoundedRational2026})

\begin{theorem}\label{theoremNonRational}
There exists a thin maximal code $X$ for which there are no bounded series $P,Q$ with thin support such that $1-\u(X)=P(1-\u(A))Q$.
\end{theorem}

We first describe the code $X$ over the alphabet $A=\{a,b,c,d\}$. Set $B=\{b,d\}$ and $C=\{b,c,d\}$. The letters $a,c$ will play a specific role.

Let $\cS$ be the family of all finite subsets $S$ of $B^+$ such that the following condition is satisfied; if $uv,v\in S$ with $u$ nonempty,
 then the first letter of $u$ is equal to its last letter. Symmetrically, let $\cT$ be the family of all finite subsets $T$ such that, if $u,uv\in T$ with $v$ nonempty, then the first letter of $v$ and its last letter differ.

 Let $m$ be a map assigning injectively a positive integer to every finite subset of $B^*$. We define
 \[
 I=\{sc^{m(S)}\mid S\in\cS,s\in S\}\cup\{\varepsilon\},\quad J=\{c^{m(T)}t\mid T\in\cT,t\in T\}\cup\{\varepsilon\}.
 \]
 and
 \begin{equation}\label{eqXNonRational}
 X=Ia((C^*\setminus JI)a)^*J.
 \end{equation}
 A product $UV$ of two sets $U,V\subset A^*$ is \emph{unambiguous} if $uv=u'v'$ with $u,u'\in U$ and $v,v'\in V$ implies $u=u'$ and $v=v'$.
 \begin{lemma}\label{lemmaIJ}
 The product $JI$ is unambigous.
 \end{lemma}
 \begin{proof}
 If $uv=u'v'$ with $u=\varepsilon$, then $u'=\varepsilon$ and $v=v'$. The case where $v=\varepsilon$ is similar.
 Let $s\in S$, $s'\in S'$ with $S,S'\in\cS$ and $t\in T$, $t'\in T'$ with $T,T'\in\cT$ be nonempty words such that
 $c^{m(T)}tsc^{m(S)}=c^{m(T')}t's'c^{m(S')}$. Then $T=T'$ and $S=S'$. Since $ts=t's'$, we may assume that
 $t=t'u$, $us=s'$ for some word $u\in B^*$. If $u$ is nonempty, its first and last letter are both equal and different, a contradiction. Therefore $u=\varepsilon$ and $t=t'$, $s=s'$.
 \end{proof}
 \begin{lemma}\label{lemmaXCode}
 $X$ is a thin maximal code over $A$ such that $aA^*a\subset X^*$.
 \end{lemma}
 \begin{proof}
 The set $X$ is thin because $aa$ is not a factor of a word in $X$.
 Consider a nonempty word $w\in X^*$.  Then $w$ has at least one occurrence of $a$. Between successive occurrences of $a$, a word in $JI$ gives,
 by Lemma~\ref{lemmaIJ}, a unique possible cutting point of the factorization and a word not in $JI$ gives no possible cutting point. Therefore $X$ is a code.
  Let us prove by induction on the length of $w\in A^*$ that $awa$ is in $X^*$. This is true if $w=\varepsilon$ (because $a\in X$)
  and also if $awa$ has no occurrence of $aa$ (because then $awa$ is in $X$ if $w\notin JI$ and $awa\in (aJ)(Ia)\subset X^2$ otherwise). Next, if $w=uaav$, then $aua,ava\in X^*$ by induction hypothesis
  and therefore $awa$ is in $X^*$.

  Since $aA^*a\subset X^*$, the set $X^*$ is dense in $A^*$. Since $X$ is a thin code, this implies that $X$ is a maximal code
  by Theorem \ref{theoremMaximalDense}.
 \end{proof}

 Arguing by contradiction, suppose that there exist two bounded $\Z$-series $P,Q$ with thin support such that $1-\u(X)=P(1-\u(A))Q$.
 Let $v_Q$ be a word which is not a factor of the support of $Q$ and $v_P$ a word which is not a factor of the support of $P$. Set
 \[ \sigma=av_Qa,\quad \tau=av_Pa.\]
 \begin{lemma}\label{lemmaLambdaP}
 One has for every $x,y\in A^*$,
 \begin{equation}\label{eqlambdaP}
 |(Q\u(X)^*,x\sigma)|=|(\u(X)^*P,\tau y)|=1.
 \end{equation}
 \end{lemma}
 \begin{proof}
 We claim that
 \[(Q\u(X)^*P,x\sigma \tau y)=(Q\u(X)^*,x\sigma)(\u(X)^*P,\tau y),\]
 for every $x,y\in A^*$. Indeed, by the choice of $v_Q,v_P$, the coefficient $(Q\u(X)^*P,x\sigma\tau y)$ is the sum of
 $(Q,u)(\u(X)^*,vaar)(P,s)$ over the $u,v,r,s$ such that $xav_Q=uv$ and $rs=v_Pay$. By definition of $X$, we have
 $vaar\in X^*$ if and only if $va,ar\in X^*$. Thus,
 \begin{align*}
 (Q\u(X)^*P,x\sigma \tau y)&=\sum_{u,v,r,s}(Q,u)(\u(X)^*,vaar)(P,s)\\
 &=\Bigl(\sum_{u,v}(Q,u)(\u(X)^*,va)\Bigr)\Bigl(\sum_{r,s}(\u(X)^*,ar)(P,s)\Bigr)\\
 &=(Q\u(X)^*,x\sigma)(\u(X)^*P,\tau y).
 \end{align*}

 This proves the claim.

Since $Q\u(X)^*P=\u(A)^*$, we have
\[
(Q\u(X)^*,x\sigma)(\u(X)^*P,\tau y)=1.
\]
 Setting $x=\varepsilon$ shows that $(\u(X)^*P,\tau y)$ does not depend on $y$, and symmetrically  $(Q\u(X)^*,x\sigma)$
 does not depend on $x$. These integers have product $1$, whence the conclusion.
 \end{proof}

 Set
 \begin{equation}
 D_Q=1+(|\sigma|+1)\norm{Q}_\infty,\quad D_P=1+(|\tau|+1)\norm{P}_\infty
 \end{equation}
 where $\norm{Q}_\infty$ and $\norm{P}\infty$ are the maximal absolute values of the coefficients of $Q$ and $P$ respectively.

 \begin{lemma}\label{lemmaDQ}
 One has for every $w\in A^*$, $S\in\cS$ and $T\in\cT$,
 \begin{equation}\label{eqMod(Q,u)}
 \sum_{w\in uS}|(Q,u)|\le 2D_Q, \quad \sum_{w\in Tv}|(P,v)|\le 2D_P
 \end{equation}
 \end{lemma}
 \begin{proof}
 We claim that
 \begin{equation}\label{eqwcm(S)s}
 (Q\u(X)^*,wc^{m(S)}\sigma)=\sum_{w=us,s\in S}(Q,u)+\sum_{\sigma=s's''}(Q,wc^{m(S)}s')(\u(X)^*,s'')
 \end{equation}
 Indeed, the first term corresponds to the factorizations $wc^{m(S)}\sigma=(u)(sc^{m(S)}\sigma)$ with $w=us$. The contribution is 0 is $s\notin S$ because $m(S)$ determines $S$ and thus  $sc^{m(S)}$ can be a prefix of $X$ only if $s$ is in $S$.
 Otherwise it is $(Q,u)$ because $sc^{m(S)}$ is in $I$ and therefore $sc^{m(S)}\sigma$ is in $X^*$.
 Indeed, since $aA^*a\subset X^*$ by Lemma \ref{lemmaXCode}, we have $\sigma\in X\*$. Set $\sigma=x_1\cdots x_n$ with $x_i\in X$. Since $x_1$ begins with $a$, we have $sc^{m(S)}x_1\in X$. Therefore $sc^{m(S)}\sigma\in X^*$. The second term corresponds to the factorizations $wc^{m(S)}\sigma=(wc^{m(S)}s')(s'')$.
 The contribution is $(Q,wc^{m(S)}s')$ if $s''\in X^*$ and 0 otherwise. The other factorizations do not contribute since a word of $X$ does not begin with $c$. This proves the claim.

 The left hand side of \eqref{eqwcm(S)s} has modulus $1$ by Lemma \ref{lemmaLambdaP}. The modulus of
 the second term of the right hand side is bounded by
 $D_Q-1$. Therefore
 \begin{equation}\label{eq(Q,u)}
 |\sum_{w=us,s\in S}(Q,u)|\le D_Q
 \end{equation}
 Since every subset of a set in $\cS$ belongs to $\cS$, the inequality \eqref{eq(Q,u)} also holds for every subsum. This implies the first equality in \eqref{eqMod(Q,u)}, by considering the subsums of positive and negative terms. The second one is proved symmetrically.
 \end{proof}

 Set $\pi(u)=2^{-|u|}$ for every $u\in B^*$.

 \begin{lemma}\label{lemmapi(u)}
 One has for every $N\ge 1$,
 \begin{equation}
 \sum_{1\le |u|\le N}\pi(u)|(Q,u)|\le 8 D_Q,\quad \sum_{1\le |v|\le N}\pi(v)|(P,v)|\le 8 D_P.
 \end{equation}
 \end{lemma}
 \begin{proof}
For any nonempty word $w$, let $F(w)$ (resp. $L(w)$) denote  the first (resp. the last) letter of $w$. Moreover, for $w\in B^*$, and
$x \in B =\{ b, d \}$, let $S_x(w)=\{v \in B^* ~|~ w=uv, L(u)=F(v)=x\}$. Then $S_x(w) \in \mathcal S$.
Indeed, let $w=uv'v''$ with $v'',v'v'' \in S_x(w)$. Then we have
$$F(v') = F(v'v'') = L(u) = x, \quad L(v') = L(uv') = F(v'') = x,$$
i.e., $v'$ begins and ends with the same letter $x$.

Let $N\geq 1$. We evaluate in two ways the sum
$$
M  = \sum_{uv\in B^{N+1}, \, L(u)=F(v)} |(Q,u)|
$$
First, let $w \in B^{N+1}$. If $w = uv$ and $L(u) = F(v) = x$, then $x \in B =\{ b, d \}$ and $v \in S_{x}(w)$, so that $w \in uS_x(w)$.
Conversely, if $w \in uS_x(w)$ with $x=b$ or $d$, then $w =uv $ and $L(u)=F(v)$. Consequently,
$$M = \sum_{w \in B^{N+1}}\sum_{w\in uS_b(w)\cup uS_d(w)} |(Q,u)|$$
Thus, using Lemma~\ref{lemmaDQ},
$$
M=\sum_{w\in B^{N+1}}\sum_{w\in uS_b(w)\cup uS_d(w)} |(Q,u)| \leq 2^{N+1}\cdot 4D_Q
$$
Secondly, $uv\in B^{N+1}$ and $L(u)=F(v)$ is equivalent to $u \in B^k$ and $v = L(u)v', v'\in B^{N-k}$, $1\leq k\leq N$. Thus
$$
M=\sum_{1\leq k\leq N}\sum_{u\in B^k}|(Q,u)|\sum_{v'\in B^{N-k}}1.
$$
It follows that
$$M=\sum_{1\leq k\leq N}\sum_{u\in B^k}|(Q,u)|\cdot 2^{N-k}.
$$
Therefore
$$M=\sum_{1\leq k\leq N}\sum_{u\in B^k}|(Q,u)|\cdot 2^{N-k} \leq 2^{N+1}\cdot 4D_Q$$
Dividing by $2^N$ gives the first inequality in the lemma.
The second one is proved similarly.
 \end{proof}

 \begin{proofof}{of Theorem~\ref{theoremNonRational}}
Since $\u(A)^*=Q\u(X)^*P$, we have
\begin{equation}\label{eqfuA}
f_{\u(A)^*}(z)=f_Q(z)f_{\u(X)^*}(z)f_P(z),
\end{equation}
where $f_S(z)$ is the series defined by \eqref{eqfS} using the Bernoulli distribution $\pi(u)=2^{-[u|}$ if $u\in B^*$ and $0$ if
$u$ contains $a$ or $c$. Since every word in $X$ contains an $a$, we have $f_{\u(X)}(z)=0$ and therefore $f_{\u(X)^*}(s)=1$. By Lemma~\ref{lemmapi(u)}, the series $f_P$ and $f_Q$ converge for $z=1$ and thus the right hand side of \eqref{eqfuA} converges for $z=1$ although the left hand side does not, a contradiction.
 \end{proofof}

 \section{Monoidal factorizations}

It is natural to ask when a factorization
 \begin{equation}\label{eqMonoidalfact}
 \u(A)^*=Q\u(M)P
 \end{equation}

 with $M\subset A^*$ a submonoid and $P,Q$ rational series implies that $M$ is free. It is true when $\u(M)=\u(X)^*$ for some  set $X\subset A^+$ and bounded rational series $P,Q$ with thin support
  by Theorem \ref{theoremBoundedRationalFact}. It is not true in general, as shown by the  following result.

 \begin{theorem}\label{theoremNonFreeFact}
 There exist a rational submonoid $M\subset A^*$ and rational series $P,Q$ such that
 \eqref{eqMonoidalfact} holds although $M$ is not free.
 \end{theorem}
 Theorem \ref{theoremNonFreeFact} will follow from the notion of monoidal factorization that we now introduce.

 A family $(M_i)_{i\in I}$ of submonoids $M_i$ of  $A^*$ indexed by a totally ordered set $I$ is a \emph{monoidal factorization} of $A^*$
if every  $w\in A^+$ can by written in a unique way
\begin{equation}
w=m_1m_2\cdots m_n,
\end{equation}
with $n\ge 1$, $m_j\in M_{i_j}\setminus\{\varepsilon\}$ and $i_1<i_2<\cdots<i_n$.

It is a \emph{rational monoidal factorization} if the submonoids $M_i$ are rational.

It was shown in \cite{Krob1987} that if $\Card(I)\le 4$ the factors of a monoidal factorization of the free monoid $M=A^*$
are free. It is asked in \cite{Krob1987} whether this is true for $\Card(I)=5$ (see also \cite[p. 592]{BerstelPerrinReutenauer2009}).
The answer was generated by AI \cite{GilburgNonFree2026}.
\begin{theorem}\label{theoremNonFreeMonoidal}
There exists a  rational monoidal factorization
\[
\u(A)^*=\u(M)_0\u(M)_1\u(M)_2\u(M)_3\u(M)_4
\] such that $M_2$ is not free.
\end{theorem}
\begin{proof}
Let $A=\{a,b,c,d\}$. Let $L$ be the set of words $w$ over $A$ such that the following conditions hold:
\begin{enumerate}
\item[(i)] $cd$ is not a prefix of $w$.
\item[(ii)] If $b$ is a prefix of $w$, then $bcd$ is a prefix of $w$.
\item[(iii)] $ab$ is not a suffix of $w$.
\item[(iv)] If $c$ is a suffix of $w$, then $abc$ is a suffix of $w$.
\end{enumerate}
It is easy to verify that $L$ is a submonoid of $A^*$. Let indeed $u,v$ be two nonempty words in $L$. Suppose that $cd$ is a prefix of $uv$.
We cannot have $u=c$ because of condition (iv). Thus $cd$ is a prefix of $u$, a contradiction with (i). This implies that $uv$ satisfies condition (i). The other conditions are similarly easily verified.
The monoid $L$ is not free because $a,abc,d,bcd$ belong to the minimal generating set of $L$ and
\begin{equation}
(abc)d=a(bcd).
\end{equation}
Finally, we claim that
\begin{equation}
\u(A)^*=(cd)^*b^*\u(L)c^*(ab)^*.
\end{equation}
is a monoidal factorization.
Indeed, each word in $A^*$ has a unique factorization of the form $(cd)^i b^j v c^k (ab)^\ell$ with $v \in L$; we leave the verification to the reader.
\end{proof}

\begin{proofof}{of Theorem~\ref{theoremNonFreeFact}}
Using Theorem~\ref{theoremNonFreeMonoidal}, let $A^*=M_0M_1M_2M_3M_4$ be a rational monoidal factorization of $A^*$
such that $M_2$ is not free. Set $Q=\u(M)_0\u(M)_1$, $M=M_2$ and $P=\u(M)_3\u(M)_4$. Then $\u(A)^*=Q\u(M)P$ with $M$ not free.
\end{proofof}
 \section{Use of AI}
 The above results were obtained using OpenAI GPT-6 Astra. The proofs have all been checked and reformulated by the authors.

\bibliographystyle{plain}
\bibliography{rationalFactorizations}
\end{document}